\documentclass[10pt,letterpaper]{article}
\usepackage[top=0.85in,left=1in,right=1in,bottom=0.85in]{geometry}
\usepackage[T1]{fontenc}
\usepackage{XCharter}
\usepackage{microtype}
\usepackage{amsmath}
\usepackage{graphicx}
\usepackage{xcolor}
\usepackage[authoryear,round]{natbib}
\usepackage[hidelinks]{hyperref}
\usepackage{longtable}
\usepackage{booktabs}
\graphicspath{{figures/r3/main_figures/}{figures/r3/appendix_figures/}}

\title{Where does the rule live? Width allocation and trial stage shape the division of labor in recurrent networks for working memory}
\author{Xuanyu Yang}
\date{December 2026}

\begin{document}

\maketitle

\begin{abstract}
\noindent When an animal makes an error in a working-memory task, it may have lost the item or applied the wrong rule, and behavior alone cannot tell these apart. Neural recordings could, but a variable that is decodable from an area need not be used there. We studied where a context-dependent rule is carried in recurrent networks built from two modules: an item module (\textit{I}) that receives the items and a task module (\textit{T}) that receives the context and the cue. Vanilla RNNs, GRUs and LSTMs were trained to apply one of three operations to a stored permutation, with the operation set jointly by context and cue in a Latin square. State swaps between trials that differ only in context located the rule. The context was decodable from \textit{I} in vanilla RNNs in which swapping the state of \textit{I} rarely changed the answer. Which module carried the rule depended on how width was divided between the modules, and differed between the moment before the cue and the moment before the answer. The size of the context $\times$ cue interaction in the signal sent from \textit{T} to \textit{I} recovered the swap result without a swap in all 68 LSTMs that the swaps had typed. Networks of this kind were consistent with the direction of errors made by two macaques.
\end{abstract}

\paragraph{Author summary.}
If someone repeats a list in the wrong order, did they remember it wrongly or follow the wrong instruction? Animals cannot tell us, and recordings of brain activity can mislead, because information that can be read out of a brain area is not necessarily what the animal uses. We built small artificial networks with two parts, one that receives the items and one that receives the instructions, and trained them on a task in which the meaning of an instruction depends on the context. By swapping the internal state of one part between two trials, we could see which part actually carries the rule. We found that information can be present in a part whose copy of it the network does not use, that the split of work depends on the size of the two parts and on the moment in the trial, and that the signal one part sends to the other reveals the split without any swap.

\section*{Introduction}

Imagine hearing \textquotedblleft{}red, blue, green'' and being asked to repeat the colors backward. If the answer is \textquotedblleft{}red, blue, green'' instead of \textquotedblleft{}green, blue, red,'' two different things could have gone wrong: the sequence may have been stored backward and the instruction followed, or the sequence may have been stored correctly and the wrong rule applied. A person can tell us which mistake they made. A monkey performing a working-memory task cannot, so when it makes an error we do not know whether it lost the item or applied the wrong rule.

Neural recordings seem the natural place to look, and in macaque prefrontal cortex they have shown how the items of a remembered sequence and their order are held \citep{xie2022,chen2024}. But reading out a variable is not the same as showing that behavior depends on it. A task rule can be decodable from a brain area even though behavior does not causally rely on it there \citep{kriegeskorte2019,hebart2018,belinkov2022}, and high representational similarity scores can arise between systems that are known to differ \citep{dujmovic2024}. This raises two questions: where does a task rule live in a set of interacting circuits, and can that division of labor be identified from activity alone?

Here we study these questions in recurrent networks \citep{mante2013,song2016,yang2019}, where the answer can be tested causally. Each network has two modules. The item module (\textit{I}) receives the items to be remembered, together with a signal sent from the task module at every time step (\textit{T}$\to$\textit{I}). The task module (\textit{T}) receives the context and the cue but never sees the items. A readout combines the states of both modules to give the answer. Which module carries the rule is therefore not fixed by the connectivity; it is what the experiments test. We trained vanilla RNNs, GRUs and LSTMs to store a permutation of seven items and then apply one of three operations to it (inverse, complement or shift). Which operation a cue calls for depends on the context, arranged as a Latin square: in the first context, cue A means inverse, B complement and C shift; in the second, A means complement, B shift and C inverse; in the third, A means shift, B inverse and C complement. The rule therefore exists only once context and cue are combined. To locate it, we used state swaps (adapted from \citealp{geiger2021}): we ran a trained network on two trials that differed only in their context, and before the cue arrived we transplanted one module's state from the donor trial into the recipient. If the recipient then gives the donor's answer, the module that was swapped carries the rule.

Three findings follow. First, information that can be decoded is not necessarily used. In 31 vanilla RNNs whose answers depended on \textit{T} before the cue, the context could be linearly decoded from \textit{I} with a median accuracy of 94.4\%, yet swapping \textit{I} almost never moved the answer to the donor's. Second, the division of labor depends on how width is divided between the modules. Before the cue, GRUs and LSTMs shifted toward reliance on \textit{I} as \textit{I} became wider, whereas vanilla RNNs continued to rely on \textit{T}; just before the query, the share of the answer carried by \textit{I} rose with \textit{I}'s width in all three architectures. Third, the division can be read without a swap. We reasoned that a network that relies on \textit{T} keeps the context in \textit{T} until the cue arrives, so that the signal \textit{T} sends to \textit{I} would combine context and cue, whereas in a network that relies on \textit{I} the context has already been passed to \textit{I} and this signal would carry mainly the cue. If so, the size of the context $\times$ cue interaction term in the \textit{T}$\to$\textit{I} signal would reveal which module a network relies on. A threshold read post hoc from 24 GRUs then classified correctly all 68 LSTMs that the swaps had assigned to either category, in two separate sets (36 of 36 and 32 of 32); the other 9 of the 77 LSTMs were factorized or condition-dependent and are not classified by this rule.

We also asked whether networks of this kind are consistent with animal behavior. On a ring task matched to that of \citet{watters2026}, 106 of 107 held-out networks made more errors to the other object's location than to the empty one, and so did both monkeys. Because the published error pattern was known before the monkey prediction was registered, and because both network types predicted the same direction, this agreement cannot show which type an animal resembles.

Most of our predictions were time-stamped by e-mail before the data they concern existed or were opened, although many were made after related results had been seen; every exception is marked. Several of them did not hold; the predictions of the main line and their outcomes are listed in S1 Appendix, and the complete list is in the earlier version of this work \citep{yang2026v3}.

\section*{Results}

\subsection*{Task, networks and state swaps}

\begin{figure}[t]
\centering
\includegraphics[width=\linewidth]{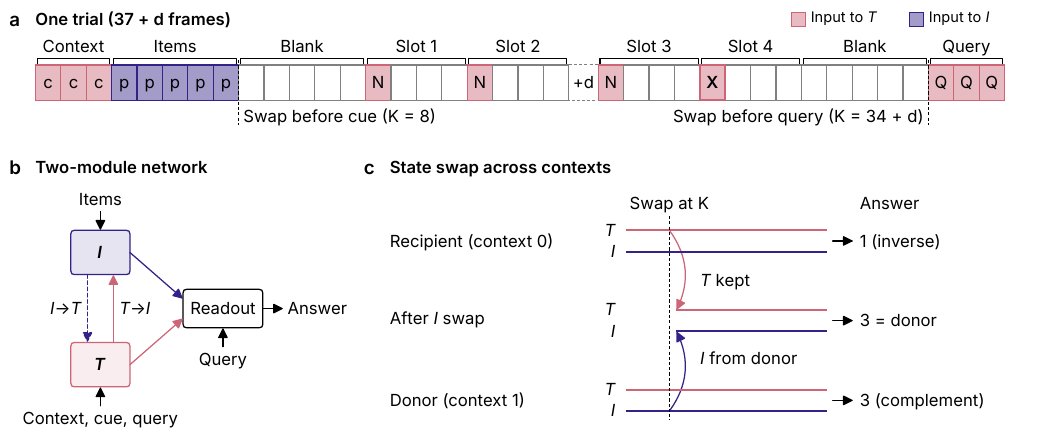}
\caption{\textbf{Task, network and state swap.} (A) One trial of $37+d$ frames: three context frames (c) and five item frames (p, the permutation), blank frames, four instruction slots (identity cue N in slots 1--3, physical cue X $\in\{$A, B, C$\}$ in slot 4; the extra delay $d$ follows slot 2), blank frames and three query frames (Q). Colors mark which module receives each input. Dashed lines mark the two swap boundaries. (B) Two-module network. \textit{I} receives the items and the \textit{T}$\to$\textit{I} signal; \textit{T} receives context, cue and query; the readout reads both modules. The dashed \textit{I}$\to$\textit{T} feedback exists only in the feedback cohorts (S3 Fig). (C) State swap: at boundary $K$, the recipient's \textit{I} state is replaced by the donor's, \textit{T} is kept, and the trial continues on the recipient's inputs. Here the recipient (context 0) answers 1 and the donor (context 1) answers 3; after the \textit{I} swap the network answers 3, the donor's answer.}
\label{fig:task}
\end{figure}

\begin{figure}[t]
\centering
\includegraphics[width=\linewidth]{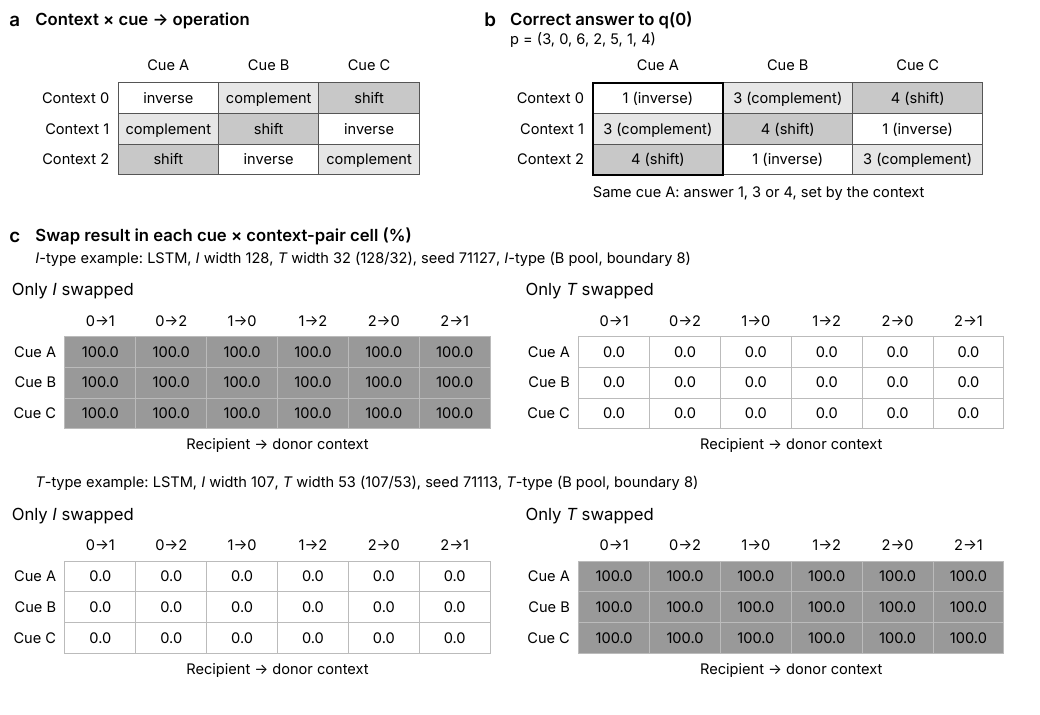}
\caption{\textbf{What the Latin square means, with two example networks.} (A) Operation assigned to each cue in each context (contexts numbered as in the code). (B) Correct answer to $q(0)$ for $p=(3,0,6,2,5,1,4)$: the same cue A gives 1, 3 or 4 depending on the context. (C) \textit{I}-swap and \textit{T}-swap R$\to$D at boundary 8 in each of the 18 cells (cue $\times$ ordered recipient$\to$donor context pair), B pool, for an \textit{I}-type LSTM (128/32, seed 71127) and a \textit{T}-type LSTM (107/53, seed 71113).}
\label{fig:latin}
\end{figure}

\paragraph{Task.} On each trial a network sees one of three contexts (3 frames), then a permutation $p$ of the seven items 0--6 (5 frames), 5 blank frames, four instruction slots (each one cue frame followed by 3 blank frames), 5 blank frames and 3 query frames (Fig~\ref{fig:task}A). Slots 1--3 carry a neutral identity cue (N); slot 4 carries the physical cue A, B or C, which selects the operation through the Latin square (Fig~\ref{fig:latin}A). The answer to query $q(i)$ is the $i$-th element of $p$ after the operation. An extra delay of $d=0$ or 10 frames follows slot 2, so a trial lasts 37 or 47 frames. Permutations are split into training, validation (V) and test (B) pools by orbit, so that no permutation of V or B, nor any permutation in its orbit, is seen in training (20, 4 and 4 of the 28 orbits). The use of permutation tasks with exactly computable answers follows earlier work on learned representations of permutations \citep{kvinge2026}.

\paragraph{Networks.} \textit{I} receives the items and \textit{T}'s output of the same frame; \textit{T} receives context, cue and query; both receive a phase signal; a small readout reads the final outputs of both modules and the query (Fig~\ref{fig:task}B). We trained vanilla rate RNNs, GRUs and LSTMs. All networks were trained with the same staged curriculum \citep{bengio2009}, in which contexts and cues are introduced in steps over six phases; whether vanilla RNNs can learn the task without it is being tested. Training ended at a fixed 100{,}000 updates of the last phase, and only networks that reached at least 95\% in each of the nine context $\times$ cue cells of both V and B were analyzed (\textquotedblleft{}qualified''). In the main comparison the total width is fixed ($\textit{I}+\textit{T}=160$) and the split between \textit{I} and \textit{T} is varied.

\paragraph{State swaps.} For a recipient trial we chose a donor trial with the same permutation, cue, delay and query but a different context, so the two trials call for different operations (Fig~\ref{fig:task}C). At a swap boundary $K$ we replaced the recipient's \textit{I} state (an \textquotedblleft{}\textit{I} swap'') or \textit{T} state (a \textquotedblleft{}\textit{T} swap'') with the donor's and let the recipient continue on its own inputs. We counted only queries whose answers under the three operations all differ, and scored R$\to$D: the fraction of such queries on which the recipient answered correctly without the swap and gave the donor's answer after it. The main boundary is $K=8$, after the items and before the first cue, where only the context differs between the trials; a second boundary lies just before the query ($K=34+d$). (This state swap is not the \textquotedblleft{}swap error'' of the working-memory literature, in which a non-target item's feature is reported; \citealp{alleman2024}.) Two controls were run for every network: swapping both modules must reproduce the donor's trial, and swapping in the recipient's own state must reproduce its own trial, each within a stated numerical tolerance (exemptions are logged; S1 Appendix).

\paragraph{Types.} R$\to$D at $K=8$ was computed in each of 18 cells (3 cues $\times$ 6 ordered context pairs). A network is \textit{I}-type if the \textit{I} swap moves at least 90\% of answers and the \textit{T} swap at most 10\% in every cell, in both V and B; \textit{T}-type if the reverse holds; and condition-dependent or factorized otherwise (Materials and methods). Fig~\ref{fig:latin}C shows one \textit{I}-type network: every \textit{I}-swap cell is at 100\% and every \textit{T}-swap cell at 0\%.

\subsection*{Information that can be decoded is not necessarily used}

\begin{figure}[t]
\centering
\includegraphics[width=\linewidth]{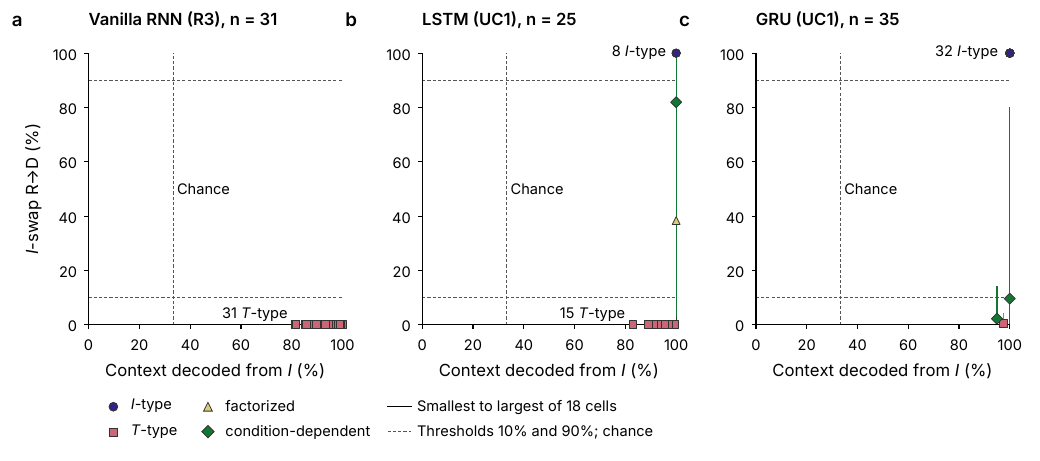}
\caption{\textbf{The context can be decoded from \textit{I}, but the answer does not always follow \textit{I}.} One point per qualified network: (A) vanilla RNNs of R3, (B) LSTMs and (C) GRUs of UC1. Horizontal axis, accuracy of a linear decoder reading the context from \textit{I} at boundary 8 (B pool; chance 33.3\%); vertical axis, \textit{I}-swap R$\to$D at the same boundary (mean over the 18 cells; vertical lines, smallest to largest cell). Dashed lines, the 10\% and 90\% type thresholds and chance.}
\label{fig:decode}
\end{figure}

Before the cue, the context is present in the state of both modules, but only one of them is used. In the 31 qualified vanilla RNNs of the first cohort, all of them \textit{T}-type, a linear decoder read the context from \textit{I} with a median accuracy of 94.4\% on held-out permutations (chance 33.3\%), whereas swapping \textit{I} moved almost no answers to the donor's (Fig~\ref{fig:decode}A). The same dissociation appeared in the LSTMs of the original gated cohort: in its 15 \textit{T}-type LSTMs the context was decoded from \textit{I} with a mean accuracy of 94.1\%, although the answer did not follow \textit{I}, while in \textit{I}-type networks (8 LSTMs and 32 GRUs) decoding was at least 99.85\% and the answer did follow \textit{I} (Fig~\ref{fig:decode}B, C). Decodability therefore marks where a variable is present, not where behavior depends on it.

\subsection*{How width is divided decides which module carries the rule}

\begin{figure}[t]
\centering
\includegraphics[width=\linewidth]{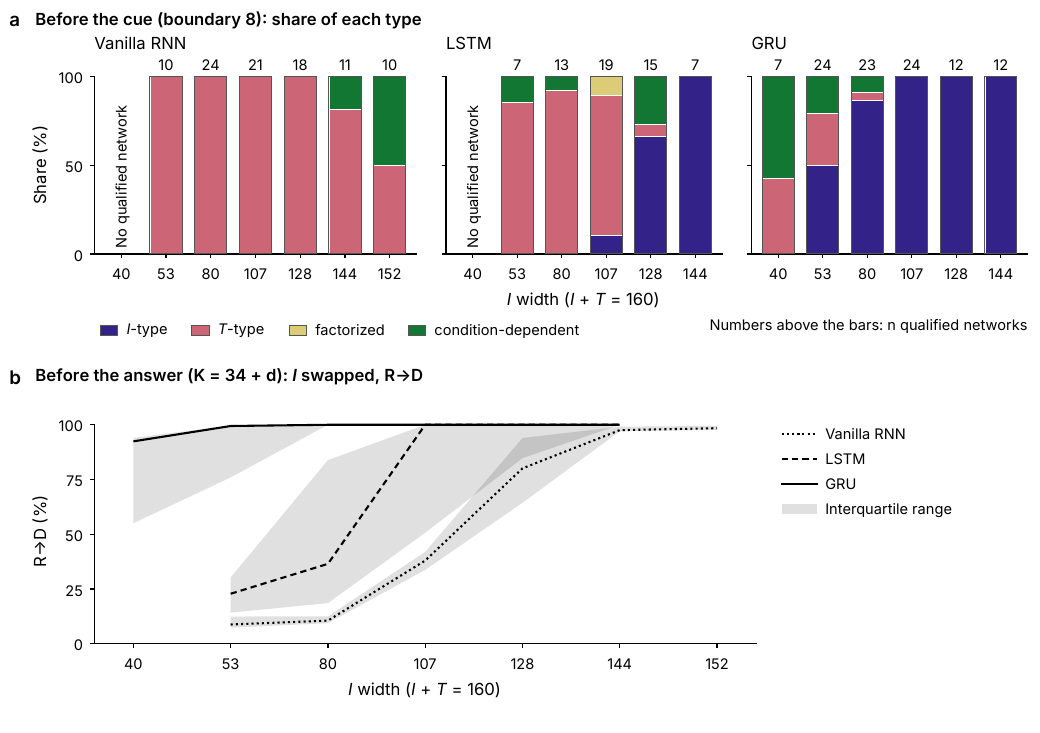}
\caption{\textbf{Dividing a fixed total width between the modules.} (A) Before the cue (boundary 8): share of each type among qualified networks, by architecture and \textit{I} width ($\textit{I}+\textit{T}=160$), pooled over the cohorts R3, UC1, UC2, RR1 and RR2; numbers above the bars, qualified networks. (B) Just before the query ($K=34+d$): \textit{I}-swap R$\to$D, median (line) and interquartile range (band) over the same networks; the R3 values come from a post hoc analysis. Every network is shown in S1 Fig.}
\label{fig:width}
\end{figure}

With the total width fixed at 160 units, we varied how it was split between \textit{I} and \textit{T} (Fig~\ref{fig:width}). Before the cue, no vanilla RNN was \textit{I}-type at any split: all qualified networks were \textit{T}-type from 53/107 to 128/32, while at the widest \textit{I} some were condition-dependent (2 of 11 at 144/16, 5 of 10 at 152/8); and in a replication with new initializations and training banks (RR1) all 32 qualified networks were \textit{T}-type. GRUs and LSTMs instead shifted toward \textit{I}-type as \textit{I} became wider. In the original cohorts, the number of \textit{I}-type networks rose from 0 of 7 at 80/80 to 6 of 7 at 128/32 and 7 of 7 at 144/16 among LSTMs, and from 0 of 7 at 40/120 to 12 of 12 at 107/53 and above among GRUs (Fig~\ref{fig:width}A).

Just before the query the picture changes. The \textit{I} swap now moved the answer in all three architectures, and the share it moved rose steadily with \textit{I}'s width: for vanilla RNNs from a median of 8.8\% at an \textit{I} width of 53 to 97.5\% at 144, and for LSTMs from 22.8\% to 100\% (Fig~\ref{fig:width}B). The trend held in the replication cohort RR1, whose criteria were frozen locally after the earlier cohorts had been seen and before its results were opened, but were time-stamped by e-mail only afterwards (group means 13.2\%, 34.6\% and 76.9\% at \textit{I} widths 80, 107 and 128; Jonckheere--Terpstra $p=1/1{,}000{,}001$, the smallest value attainable with $10^6$ permutations), and it did not depend on how long the network waited between cue and query: in RR1, moving the cue from slot 4 to slot 1 changed the group mean by at most 0.4 percentage points at every width. Vanilla RNNs thus keep the rule in \textit{T} before the cue, yet by the time they answer, how much of the result sits in \textit{I} is set by \textit{I}'s width. GRUs reached high values already at narrow \textit{I} (median 92.4\% at an \textit{I} width of 40).

One preregistered replication did not hold. In the LSTM replication (RR2), 4 of 8 qualified networks at 128/32 were \textit{I}-type, short of the two thirds predicted from the original cohort (6 of 7); the other four were three condition-dependent networks and one \textit{T}-type network. A larger follow-up (RR3, up to 60 seeds per cell) could not decide whether the width of \textit{T} or the ratio of the two widths sets the LSTM type; read post hoc, the widths of both modules seem to matter. We return to this in the Discussion.

\subsection*{The division can be read without a swap}

A state swap is not possible in a brain. We therefore asked whether the division of labor leaves a signature in activity. Our reasoning was as follows. If a network relies on \textit{T}, \textit{T} has to keep the context until the cue arrives and could then send \textit{I} a signal that depends on context and cue jointly; if it relies on \textit{I}, the context has already been passed to \textit{I}, and the signal \textit{T} sends after the cue would depend mainly on the cue. The readout also receives \textit{T} directly, so this reasoning is a hypothesis about the \textit{T}$\to$\textit{I} path, not a necessity. We decomposed the \textit{T}$\to$\textit{I} signal, condition by condition, into a context term, a cue term and a context $\times$ cue interaction term, and took X1, the largest interaction amplitude before the query.

\begin{figure}[t]
\centering
\includegraphics[width=\linewidth]{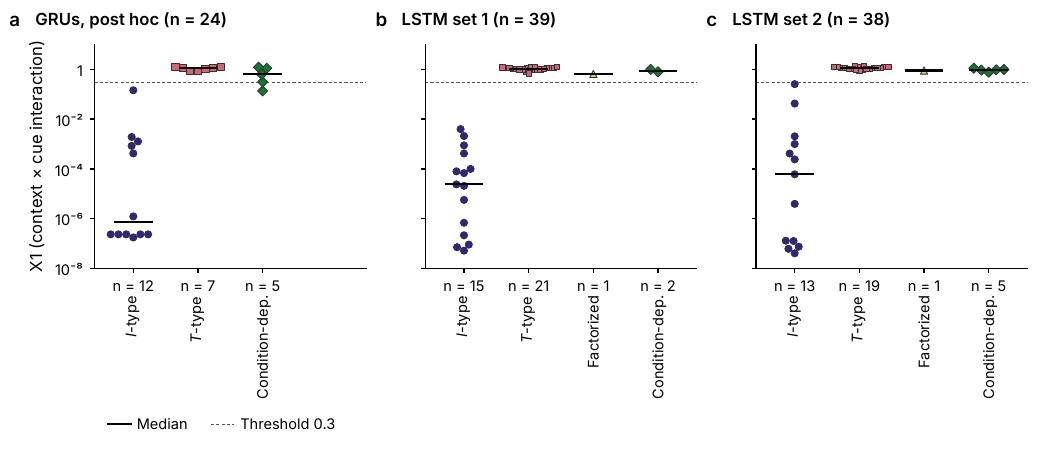}
\caption{\textbf{A criterion that needs no swap.} X1, the largest context $\times$ cue interaction term in the \textit{T}$\to$\textit{I} signal before the query (log axis), by swap type; lines, medians; dashed line, threshold 0.3. (A) 24 GRUs, post hoc; the threshold was taken from here. (B, C) Two LSTM sets (39 networks from UC1 and UC2, 38 from RR2), judged separately with the threshold fixed in advance.}
\label{fig:x1}
\end{figure}

The idea was first explored on 24 GRUs whose types were already known, and a threshold of $\mathrm{X1}=0.3$ was read from them (post hoc; Fig~\ref{fig:x1}A). The threshold was then applied, unchanged and with a registered prediction, to two separate sets of LSTMs (39 and 38 networks). It reproduced the swap type in 36 of 36 and 32 of 32 networks that the swaps had classified as \textit{I}-type or \textit{T}-type (Fig~\ref{fig:x1}B, C). In these LSTMs a swap-free readout of the \textit{T}$\to$\textit{I} signal thus agreed with the swap type of every network that the swaps typed as \textit{I}-type or \textit{T}-type (68 of 77; the other 9 were factorized or condition-dependent and are not classified by this rule). Whether the network uses this component of the signal is a separate question, which requires intervening on it. Whether partial and noisy observation of the same signal suffices is the subject of an ongoing preregistered analysis.

\subsection*{Networks and macaques make the same kind of error}

\begin{figure}[t]
\centering
\includegraphics[width=\linewidth]{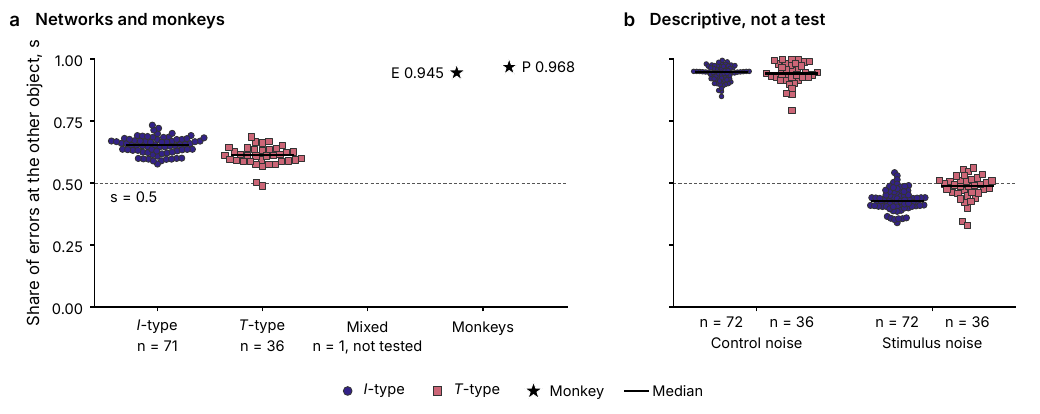}
\caption{\textbf{Error direction in networks and in two monkeys.} (A) Share $s$ of two-object errors that land on the other object's location rather than on the empty one, with each network brought to 80\% correct by input noise (the monkeys' accuracy was not matched), for each validation network of the ring task (one mixed network not tested) and for the two monkeys of \citet{watters2026} (stars); dashed line, $s=0.5$. (B) Descriptive, development-group networks: errors produced by noise on the control inputs only or on the stimulus only.}
\label{fig:monkeys}
\end{figure}

Finally, we asked whether these networks behave like animals. \citet{watters2026} showed macaques one to three objects, removed them, presented a cue naming one object and recorded a saccade to its remembered location. We trained networks on a matched ring task and measured $s$, the share of errors on two-object trials that land on the other object's location rather than on the empty one, with each network brought to 80\% accuracy by input noise. After seeing a development group in which every typed network had $s>0.5$, we registered that held-out networks of both types would do the same: 71 of 71 \textit{I}-type and 35 of 36 \textit{T}-type validation networks did (one further validation network was of mixed type and was not tested). Before opening the monkey data files, we registered that each monkey would also have $s>0.5$; both did (E 0.945: 1,418 of 1,501 such errors went to the other object, 14 sessions; P 0.968: 239 of 247, 10 sessions; Fig~\ref{fig:monkeys}A). This is a consistency test, not a blind one: the published error pattern was known when the prediction was made. And because \textit{I}-type and \textit{T}-type networks predict the same direction, the match cannot tell which type a monkey resembles.

\section*{Discussion}

We asked where a task rule lives when two circuits interact, and whether that can be read from activity. In recurrent networks performing a context-dependent working-memory task, three answers emerged. A variable can be highly decodable from a module whose copy of it behavior does not follow. Which module carries the rule depends on how width is divided between the modules, and differs between the moment before the cue and the moment before the answer. And the division leaves a signature in the signal one module sends the other, strong enough to recover the swap result without a swap.

\paragraph{Decoding and causal use.} The first result echoes a concern raised for neural data \citep{kriegeskorte2019}: in our networks the context was decodable from \textit{I} (median 94.4\%) in networks in which swapping the state of \textit{I} almost never moved the answer to the donor's. In a brain, such a module would look like a candidate site for the rule; the state swap shows that, in these networks, the rule is not read from it. \textit{I} is still needed for the answer, since only \textit{I} receives the items.

\paragraph{Before the cue and before the answer.} Asking \textquotedblleft{}which module holds the rule'' has two answers in the same network. Before the cue, what a swap moves is the context, since the operation is fixed only when the cue arrives; just before the query, it is the result of the operation. Before the cue, no qualified vanilla RNN met the \textit{I}-type criterion at any width, although the context was decodable from \textit{I}. Before the answer, how much of the result has been handed to \textit{I} grows smoothly with \textit{I}'s width in all three architectures. A division of labor measured at a single moment can therefore be misleading. Time-resolved swaps (S1 Appendix) show when the dependence on \textit{I} changes, not when a rule is written.

\paragraph{Relation to earlier work.} Closest in method is \citet{masse2019}, who shuffled neuronal activity or short-term synaptic efficacies across trials in trained recurrent networks and measured the loss of accuracy. Here the swap targets one module, and the answer it should produce is computed in advance for every query, following the logic of interchange interventions \citep{geiger2021}. \citet{eisen2025} also ask how one area of a two-area recurrent network trained on a working-memory task controls the other; they estimate control from learned Jacobian dynamics and steer the network with optimized inputs, whereas a state swap copies a state from a trial that differs only in context, so that the target answer is fixed by the task. Multi-region and modular networks are increasingly used to model interactions between brain areas \citep{perich2020,michaels2020}, and networks trained on many tasks develop clusters of units, or reusable dynamical motifs, for shared subcomputations \citep{yang2019,driscoll2024}. That the division of labor changes with width agrees with work showing that structurally separate modules specialize only under some conditions of resources and input structure \citep{bena2025}, that two merging pathways can self-organize into contextual and sensory modules \citep{hao2026}, and that the subspaces holding working-memory contents depend on the recurrent architecture \citep{lei2024}; other models fix the division in advance, with one module for the rule and one for sensorimotor mapping \citep{liuwang2024}. In monkeys, the format in which an area holds task information predicts how stimulating it changes behavior \citep{ruff2026}, behaviorally equivalent strategies can be told apart by comparing prefrontal geometry with trained networks \citep{qian2026}, and communication between two regions can be described as a shared low-dimensional subspace \citep{semedo2019,gonzalez2026}, a natural place to look for a counterpart of the \textit{T}$\to$\textit{I} signal. Closest in question is \citet{alleman2024}, who analysed population recordings from monkeys in two multi-item working-memory tasks and found that swap errors arose when correctly remembered information was selected, with no consistent evidence for errors in encoding, storage or reading the cue. Their analysis locates errors in time from recordings; the swaps here ask, in model networks, which module's state an answer follows, and the \textit{T}$\to$\textit{I} readout is a candidate for doing the same from recordings.

\paragraph{A signature in the \textit{T}$\to$\textit{I} signal.} The swap-free criterion uses only the signal one module sends the other; its interaction term is a form of the nonlinear mixed selectivity found in prefrontal neurons \citep{rigotti2013}, here measured in the signal between two modules. It was found post hoc on GRUs and confirmed on LSTMs, but only in networks whose modules were defined by design. In a brain, the two populations and the signal between them would first have to be identified. We are testing how much of the criterion survives when only part of the units, few trials and spiking noise are available.

\paragraph{What did not hold.} Several registered predictions failed, and they are listed with the others (S1 Appendix). Two failures shaped the interpretation. Adding a feedback path from \textit{I} to \textit{T} changed the division rather than leaving it intact; a follow-up with a range of feedback dimensions then agreed with the direction of that change, but this was a weak test by its own protocol, because the prediction was made after the first result had shown both ends of the range. In LSTMs, the replication at 128/32 fell short mainly because some networks settled in a condition-dependent state. One possible explanation, recorded before it was tested, is that the hand-over of the rule from \textit{T} to \textit{I} during training was left incomplete in these networks; this will be tested by continuing their training.

\paragraph{Limitations.} The modules are defined by the design, not discovered. The task is abstract. Training history matters: in a grid crossing 16 sets of initial weights with 16 training sets, neither the same initial weights nor the same training data made two networks much more likely to end in the same type (S1 Appendix), so a type is a property of a trained network, not of its architecture alone. Other operations (selection of an item, insertion into a stored sequence), in which the cue names its target directly instead of combining with a context, are reported in S1 Appendix as side lines; whether the present picture holds for them under a Latin-square design is the subject of ongoing work. The macaque comparison is a consistency check on one dataset, and a blind test on new neural data remains to be done.

\paragraph{Outlook.} We began with two kinds of error, losing the item and applying the wrong rule. A hypothesis that follows from this work, and that the present results do not test, is that networks making these two kinds of error differ in where the rule lives, and that this difference is visible in the signal between modules. Testing it on recordings from interacting brain areas is the next step; a blind test is planned on the selection-task recordings of \citet{panichello2021}, with predictions registered before the data are opened.

\section*{Materials and methods}

Full methods, all registered predictions with their outcomes, and the side-line experiments are in S1 Appendix. In brief: task generation, orbit split of permutations, network equations and initialization, the staged curriculum, qualification criteria, the swap procedure and its controls, the type rule, the decoder (ridge regression with the penalty chosen on the validation pool), the decomposition of the \textit{T}$\to$\textit{I} signal, and the statistical tests (Jonckheere--Terpstra trend tests; Fisher's exact, exact binomial and sign tests; Spearman correlations and other permutation tests, with training banks as exchangeability blocks where models share a bank \citep{winkler2014}; Holm correction within the families for which it was registered) are described there. Each analysis is labelled as registered and time-stamped by e-mail before the data existed or were opened, frozen locally only, or post hoc; the record of each stamp (date, SHA-256 of the registered file) is listed with each prediction in the earlier version of this work \citep{yang2026v3}.

\paragraph{Data and code availability.} Code and per-network result tables will be released with the journal version of this work. The frozen files of every analysis are listed with their SHA-256 hashes in the earlier version \citep{yang2026v3}. The macaque data are those of \citet{watters2026}, available as described there.

\section*{Acknowledgments}
I thank Henry Kvinge, Michael R.\ Zeng and Junaid Hasan for introducing me to combinatorics. I thank Arkamouli Debnath, Giovanni Inchiostro, Leopold Mayer and Ian Selvaggi, who guided me through my first research project and gave me valuable early research experience. I thank Soumik Pal, who told me, while we were working on a project together, that negative results are also valuable; this helped me keep going. I thank Tong Guo for insights into signal processing. Computing resources were provided by the University of Washington's Hyak Tillicum cluster, with credits from the UW Research Computing Club and the UW Math AI Lab.

\section*{Use of AI tools}
The author posed the question that started this work (whether similar representations are functionally interchangeable), chose permutation relations as the working-memory task, and made the decisions that shaped the study: shifting the focus to the division of labor between modules, testing it across architectures, widening the item module (I) (which produced the width curve), and running the training-order experiment (S1 Appendix, section E). The author selected among candidate designs, adopted all preregistered predictions, interpreted the results, and takes full responsibility for the work. LLM assistants (ChatGPT, Codex, Claude, Claude Code) proposed candidate architectures and readouts and drafted some predictions; the two-module architecture and the state-swap readout were first written down by ChatGPT in discussion with the author and are consistent with existing interchange-intervention methods. The assistants assisted with implementing and running the code and with drafting text, under the author's direction; the author checked and revised the text.

\bibliographystyle{plainnat}

\clearpage
\appendix
\setcounter{figure}{0}
\setcounter{table}{0}
\renewcommand{\thefigure}{S\arabic{figure}}
\renewcommand{\thetable}{S\arabic{table}}
\section*{S1 Appendix}

This appendix gives the methods in full, the cohorts, every registered prediction of the main line with its outcome, six supplementary figures, and the side-line experiments. The numbers are taken from the frozen reports and result files of each cohort; the earlier version of this work (v3; \citealp{yang2026v3}) lists the frozen files with their SHA-256 hashes and the e-mails that time-stamped them.

\subsection*{A. Methods}

\paragraph{Task.} Each trial presents a permutation $p$ of the seven values 0--6, encoded as a $7\times7$ one-hot array (49 channels) shown on each of five item frames. A trial consists of 3 context frames, 5 item frames, 5 blank frames, four instruction slots (each one cue frame followed by 3 blank frames, with an extra delay of $d=0$ or 10 blank frames after slot 2), 5 blank frames and 3 query frames, so that it lasts $37+d$ frames. The context frames carry one of three context channels; a cue frame carries one of four cue channels, N, A, B or C; a five-channel phase signal marks context, item, blank, cue and query frames. There is no input noise. N is the identity in every context; the physical cues are assigned to operations by the Latin square of Table~\ref{tab:latin}. The operations act on a permutation $q$ as follows: inverse gives $q^{-1}$, complement gives $q(i)\mapsto 6-q(i)$, and shift gives $q(i)\mapsto q(i)+1 \pmod 7$. The operations of the four slots are applied in order to $p$. A query gives an index $i$ and one of two kinds, asking for $q(i)$ or for $q^{-1}(i)$; the network answers with seven logits at the last frame. In the standard evaluations used for qualification and swaps, slots 1--3 carry N and slot 4 carries A, B or C; the RR1 slot-1 analysis moves the physical cue to slot 1. Each evaluation uses every permutation of the pool with all 14 queries (7 indices $\times$ 2 kinds), both delays and all three contexts.

\begin{table}[h]
\centering\small
\caption{Operation assigned to each physical cue by each context (numbering as in the code).}
\label{tab:latin}
\begin{tabular}{llll}
\toprule
Context & A & B & C\\
\midrule
0 & inverse & complement & shift\\
1 & complement & shift & inverse\\
2 & shift & inverse & complement\\
\bottomrule
\end{tabular}
\end{table}

\paragraph{Permutation pools.} The 5,040 permutations form 28 orbits under the group generated by the three operations (orbit sizes 14--392). Whole orbits were assigned, before any training, to a training pool (20 orbits, 3,276 permutations), a validation pool V (4 orbits, 882) and a test pool B (4 orbits, 882). Because each pool is a union of orbits, any sequence of operations maps a V or B permutation to a permutation of the same pool. All main-task cohorts share these pools and every fixed evaluation input, so the replications are not replications with new test permutations.

\paragraph{Networks.} \textit{T} receives the context, cue, phase and query channels ($3+4+5+7+2=21$ channels). \textit{I} receives the 49 item channels, \textit{T}'s output in the same frame and the 5 phase channels. Within each frame \textit{T} is updated first and \textit{I} second. The readout receives the outputs of both modules in the last frame and the 9 query channels, and maps them through one hidden layer of 64 rectified linear units to 7 logits. In the vanilla rate RNN each module follows
\[
h_t=(1-\alpha)\,h_{t-1}+\alpha\tanh\!\left(W_{\mathrm{in}}x_t+W_{\mathrm{rec}}h_{t-1}+b\right),\qquad \alpha=0.2,
\]
with input weights and biases drawn uniformly from $\pm1/\sqrt{n}$ ($n$, module width) and orthogonal recurrent weights with gain 1. LSTM and GRU modules are PyTorch \texttt{nn.LSTM} and \texttt{nn.GRU} with default initialization; the state of an LSTM module is its hidden state $h$ and cell state $c$, and its output is $h$. In evaluation every architecture is advanced one frame at a time. In the main width comparison the two widths sum to 160; the crossed-width cells of RR2 and RR3 (for example 128/80, 80/32 and 200/80) do not. Width and capacity are not separated: at 80/80, 107/53 and 128/32 the two recurrent modules together have 25,360, 26,980 and 29,248 parameters in the vanilla RNN, 76,560, 81,420 and 88,224 in the GRU and 102,080, 108,560 and 117,632 in the LSTM (about 15\% more from 80/80 to 128/32); the readout has 11,335 parameters; and the \textit{T}$\to$\textit{I} message has as many dimensions as \textit{T} has units.

\paragraph{Training and qualification.} Updates used Adam (learning rate $10^{-3}$, no weight decay), batches of 128 trials, gradient-norm clipping at 1 and the cross-entropy of the final-frame answer. Training ran through six phases (Table~\ref{tab:curr}). Every 500 updates the network was checked on a fixed, balanced V set for the current phase; a check passes when overall accuracy is at least 97\% and accuracy is at least 95\% in every stratum of context, operation, delay, query kind, presence of a physical cue, and context $\times$ cue. Two consecutive passes advance the run; a run that reaches the cap of phases 1--4b without them stops there. Phase 5 always runs 100,000 updates; the learning rate stays at $10^{-3}$ until the second consecutive pass in phase 5 and then follows a cosine schedule to $10^{-4}$ at the last update. The endpoint is the state after the last update; no intermediate state is selected. Training batches were generated before training and stored as banks, one per replicate index. A run is \emph{qualified} when it completed phase 5 with a passing final check and, in both V and B, reached at least 95\% in each of the nine context $\times$ cue cells (24,696 queries per cell). Unqualified runs were kept and reported; they receive no type and were neither replaced nor rerun.

\begin{table}[h]
\centering\small
\caption{Curriculum. Timing: context / item / initial blank / cue / blank after cue / final blank / query frames.}
\label{tab:curr}
\begin{tabular}{lllll}
\toprule
Phase & Timing & Contexts & Physical cues & Update cap\\
\midrule
1 & 1/3/0/1/0/0/1 & 0 & none & 20,000\\
2 & 3/5/2/1/1/2/3 & 0, 1, 2 & none & 20,000\\
3 & 3/5/5/1/3/5/3, $d\in\{0,10\}$ & 0, 1, 2 & none & 20,000\\
4a & as phase 3 & 0 & A, B & 60,000\\
4b & as phase 3 & 0 & A, B, C & 60,000\\
5 & as phase 3 & 0, 1, 2 & A, B, C & fixed 100,000\\
\bottomrule
\end{tabular}
\end{table}

\paragraph{State swaps and R$\to$D.} A swap at boundary $K$ takes place after both modules have completed frame $K$ and before frame $K+1$. The swapped module takes the state it had at the same boundary in the donor trial (for LSTMs, both $h$ and $c$); the other module keeps the recipient's state, and the trial continues with the recipient's inputs. Boundary 8 follows the context and item frames and precedes every cue; the frozen code asserts that donor and recipient inputs are identical from frame 9 onward. The pre-query boundary is $Q=34+d$. Recipient and donor share the permutation, the physical cue, the delay and the query, and differ in context (six directed context pairs). A query is \emph{distinguishable} when the three contexts prescribe three different answers; for each physical cue, 7,780 of the 12,348 B queries are distinguishable. In each layer (one cue, one directed pair, one query kind, one delay) R$\to$D is the number of distinguishable queries that the unperturbed recipient answers correctly and the swapped trial answers with the donor's answer, divided by the number of distinguishable queries. A model's value is the mean over the 72 layers; B is primary. Two controls are run for every model: putting a module's own state back must reproduce the trial, and taking both modules from the donor must reproduce the donor trial, each within the numerical guards below.

\paragraph{Type rule.} For each of the 18 cells of physical cue $\times$ directed context pair, \textit{I}-swap and \textit{T}-swap R$\to$D at boundary 8 are averaged over delays and query kinds. A model is \textit{I}-type in a pool when, in all 18 cells, the \textit{I}-swap R$\to$D is at least 0.9 and the \textit{T}-swap R$\to$D at most 0.1, and \textit{T}-type in the reverse case. For the factorized label, each ordering $(a,b,z)$ of the three contexts defines a code that predicts whose answer the network gives when \textit{I} comes from context $m$ and \textit{T} from context $c$ ($m\neq c$): if $c=a$, the prediction is $a$ (none when $m=z$); otherwise it is $z$ when $m=z$ and $b$ otherwise, giving 15 predicted cells. A code passes when each cell reaches 0.9; it is chosen on V (highest minimum, then highest mean) before B is analysed. A model is \textit{I}-type if it is \textit{I}-type in both V and B, otherwise \textit{T}-type if \textit{T}-type in both, otherwise factorized if the V-chosen code passes in both, otherwise condition-dependent. Because the \textit{I} swap of pair $(r,d)$ and the \textit{T} swap of pair $(d,r)$ produce the same hybrid trials, the two clauses of the rule are one piece of evidence, not two.

\paragraph{Numerical guards.} The Frame-8 analyses of R3, UC1, UC2 and RR1 required a maximum logit difference on the diagonal of at most $5\times10^{-5}$, a sham difference of 0, no argmax mismatch for full-donor states and a hidden-state difference of at most $10^{-6}$. Later analyses used rules H1--H5 (argmax equal to the reference; equal float32 bits on the same path; finite logits; $|{\rm error}|\le10^{-2}+10^{-3}|{\rm reference}|$; per query, maximum error below a quarter of the reference top-2 margin). Under the exemption H5-A1, a query violating H5 is exempt when its argmax equals the reference, its maximum error is at most $10^{-4}$ and the top-2 margin is below $4\times10^{-4}$; every exemption is logged. Logged exemptions: RR1 time-resolved analysis, 22 (one query of one model, V pool); RR2 Frame-8, 12 (all in unqualified models); RR2 pre-query, 1; B Frame-8, 6; UC2 time-resolved, 24 (two GRUs). Removing them changes no B value or verdict. The totals for the RR1 slot-1 analysis, C, RR3, EXP1 and EXP2 are not stated in their reports.

\paragraph{Decoding.} The context was decoded linearly from \textit{I}'s hidden state at boundary 8, one row per permutation and context: fitted on the training pool (9,828 rows), penalty chosen on V (2,646 rows) and scored once on B (2,646 rows, 882 per context; chance 33.3\%). Features were standardized with the training mean and standard deviation; a class-balanced ridge regression with unpenalized intercept was fitted for penalties $10^{-6}$, $10^{-4}$, $10^{-2}$, 1 and 100, and the penalty with the highest tie-aware balanced accuracy on V was kept (equal scores go to the larger penalty). The same frozen code was used for R3 and UC1.

\paragraph{The \textit{T}$\to$\textit{I} signal.} At full precision and with fixed weights, the output that \textit{T} sends to \textit{I} (for LSTMs, $h$) was recorded in each pre-query frame for the nine combinations of context and slot-4 cue (slots 1--3 N). In each frame, with $g$ the mean over the nine conditions, the context term is the mean over cues minus $g$, the cue term the mean over contexts minus $g$, and the interaction the remainder; magnitudes are maxima of absolute values over conditions and units. X1 is the largest interaction magnitude over the pre-query frames and X2 the magnitude of the context term in the frame before the slot-4 cue. Delay 10 is primary. The registered predictions were: X1 and X2 larger in \textit{T}-type than in \textit{I}-type networks (one-sided permutation tests, 100,000 shuffles), and X1 $\ge 0.3$ classifies the swap type with at least 85\% agreement.

\paragraph{Statistics.} The statistical unit is the independently initialized qualified model. Ordered trends across widths were tested with one-sided Jonckheere--Terpstra tests (ties count one half; exact $p$ with three groups and at most 30 models, otherwise $10^6$ permutations, $p=(b+1)/(10^6+1)$). Type shares were compared with two-sided Fisher's exact tests. EXP1 used a Cochran--Armitage trend statistic with a permutation null; EXP2 used permutation and two-way bootstrap tests; the ring task used exact one-sided sign tests with Holm's correction over the two types; each monkey was tested with an exact binomial test and a Poisson-binomial Monte Carlo test, Holm-corrected within the animal. As post hoc sensitivity analyses, trend tests were repeated with training banks as exchangeability blocks \citep{winkler2014}; none changed a registered verdict, but the significance of one test, RR2 L4, depends on treating networks that share a training bank as independent (registered test $p=0.0046$; blocked by bank $p=0.073$). Thresholds include equality where the prediction files say so.

\subsection*{B. Cohorts}

\begin{table}[h]
\centering\small
\caption{Cohorts on the main task. Seeds and cells were listed before training; no seed was replaced.}
\label{tab:cohorts}
\begin{tabular}{lll p{5.4cm}}
\toprule
Cohort & Architecture & Cells (\textit{I}/\textit{T}) & Runs per cell; notes\\
\midrule
R3 & vanilla RNN & 80/80, 107/53, 128/32 & 12\\
UC1 & LSTM, GRU & 80/80, 107/53, 128/32 & 12\\
UC2 & vanilla RNN & 40/120, 53/107, 144/16, 152/8 & 12 (3 screening + 9)\\
UC2 & LSTM, GRU & 40/120, 53/107, 144/16 & 12 (3 screening + 9)\\
RR1 & vanilla RNN & 80/80, 107/53, 128/32 & 12; new initializations and banks\\
RR2 & LSTM & 80/80, 107/53, 128/32, 128/80, 80/32 & 12\\
RR2 & GRU & 53/107, 80/80, 107/53 & 12\\
B & vanilla RNN, LSTM & 80/80, 128/32; feedback $k=2$, 8, width of \textit{I} & 12\\
RR3 & LSTM & 128/53, 64/32, 200/80; repeats 128/32, 128/80, 80/32 & up to 60, started in list order until 30 qualified\\
RR3 & GRU & 107/107, 40/80; repeat 53/107 & 60, 60, 48\\
EXP1 & LSTM & 80/80, feedback $k=2$, 8, 16, 32, 53, 80 & 12\\
EXP2 & GRU, LSTM & GRU 53/107, LSTM 128/80, GRU 40/80 & $16\times16$ grid of initial weights $\times$ training banks\\
\bottomrule
\end{tabular}
\end{table}

\subsection*{C. Registered predictions of the main line}

Table~\ref{tab:pred} lists every registered prediction or criterion of the main line with its outcome. Class 1: time-stamped by e-mail before the data concerned existed or were opened. Class 2: frozen locally only, or time-stamped only after the results. $\ddagger$: registered after related results had been seen (earlier cohorts, or the results from which a threshold or direction was taken). Failed and undecided predictions are listed with the same detail as those that held. Several predictions and criteria were drafted with an AI assistant and adopted by the author; v3 \citep{yang2026v3} gives the proposer of each.

{\small
\setlength{\tabcolsep}{4pt}
\begin{longtable}{p{1.7cm} p{6.2cm} p{1.0cm} p{3.9cm} p{2.0cm}}
\caption{Registered predictions of the main line and their outcomes.}\label{tab:pred}\\
\toprule
Batch & Prediction or criterion & Class & Result & Verdict\\
\midrule
\endfirsthead
\toprule
Batch & Prediction or criterion & Class & Result & Verdict\\
\midrule
\endhead
R3 & \textit{I}-type share differs between 128/32 and 80/80 (no direction) & 2 & 0/8 vs 0/12, $p=1$ & not significant\\
UC1 & \textit{I}-type share at 128/32 differs between architectures & 2$\ddagger$ & LSTM vs RNN 6/7 vs 0/8, $p=0.0014$; GRU vs RNN 12/12 vs 0/8, $p=7.9\times10^{-6}$ & ``different''\\
UC2 Q1 & LSTM 40/120 and 53/107: at most one \textit{I}-type each & 1$\ddagger$ & 53/107: 0 of 7; 40/120: none analysed & holds; not decidable\\
UC2 Q2 & LSTM 144/16: \textit{I}-type share $\ge$ 75\% & 1$\ddagger$ & 7/7 & holds\\
UC2 Q3 & vanilla RNN 53/107 and 40/120: pre-query mean $\le$ 10\% & 1$\ddagger$ & 53/107: 10.07\%; 40/120: none qualified & fails; not decidable\\
UC2 Q4 & vanilla RNN 144/16 and 152/8: pre-query mean $\ge$ 75\% & 1$\ddagger$ & 97.0\%, 97.6\% & holds\\
UC2 Q5 & GRU 144/16 \textit{I}-type $\ge$ 90\%; 53/107 and 40/120 $<$ 73\% & 1$\ddagger$ & 12/12; 4/12; 0/7 & holds\\
A5 P1 & UC1 LSTM pre-query \textit{I}-swap R$\to$D rises with \textit{I} width & 2$\ddagger$ & Holm $p=0.0019$ & holds\\
A5 P2 & UC1 LSTM hand-over earlier with \textit{I} width & 2$\ddagger$ & Holm $p=3.2\times10^{-5}$ & holds (largely from pre-cue types)\\
A5 P3 & added error after replacing the \textit{T}$\to$\textit{I} message: \textit{T}-type same-operation $<$ 5\%; \textit{I}-type same-operation $>$ 50\%; \textit{I}-type different-operation $<$ 5\% & 2$\ddagger$ & medians 0.0\%, 86.5\%, 0.0\% & holds\\
A5 P4 & every \textit{I}-type GRU hands over by boundary 8; median pre-query $>$ 90\% & 2$\ddagger$ & 8/8, 12/12, 12/12; 100\% & holds\\
A5, UC2 & pre-query trend over all UC2 widths & 2$\ddagger$ & empty 40/120 group & not decidable\\
RR1 R1 & at every width, at least two thirds of qualified vanilla RNNs \textit{T}-type and none \textit{I}-type & 2$\ddagger$ & \textit{T}-type 12/12, 10/10, 10/10 & holds\\
RR1 R2 & pre-query R$\to$D rises with \textit{I} width; 80/80 $\le$ 30\%; 128/32 $\ge$ 65\% & 2$\ddagger$ & $J=331$ of 340, $p=1/1{,}000{,}001$; 13.2\%; 76.9\% & holds\\
RR1 slot 1 & cue in slot 1: P-a to P-f (20 decisions on curve shape, delay and the rule-neutral signal) & 1$\ddagger$ & e.g.\ $|$slot 1 $-$ slot 4$|\le$ 0.4 points per width & all 20 hold\\
RR2 L1 & LSTM 80/80: \textit{T}-type $\ge$ 2/3, \textit{I}-type $\le$ 1 & 1$\ddagger$ & 5/6 \textit{T}; 0 \textit{I} & holds\\
RR2 L2 & LSTM 128/32: \textit{I}-type $\ge$ 2/3, \textit{T}-type $\le$ 1 & 1$\ddagger$ & 4/8 \textit{I}; 1 \textit{T} & fails\\
RR2 L3 & LSTM 107/53: more \textit{T}- than \textit{I}-type & 1$\ddagger$ & 7 vs 0 & holds\\
RR2 L4 & LSTM Frame-8 \textit{I}-swap R$\to$D rises with \textit{I} width & 1$\ddagger$ & $p=0.0046$ (blocked by bank, $p=0.073$, post hoc) & holds\\
RR2 L5 & LSTM pre-query: 80/80 $\le$ 70\%, 128/32 $\ge$ 85\% & 1$\ddagger$ & 41.0\%; 66.4\% & fails\\
RR2 joint & LSTM replication (L1, L2, L4) & 1$\ddagger$ & L2 fails & fails\\
RR2 G1--G5 & GRU: 107/53 \textit{I}-type; 80/80 \textit{I}-type $\ge$ 1/2; 53/107 mixed; Frame-8 trend; 107/53 pre-query $\ge$ 90\% & 1$\ddagger$ & 12/12; 12/12; 8/12 \textit{I}-type; $p=1/1{,}000{,}001$; 100\% & G3 fails, others hold; joint holds\\
RR2 crossed & 128/80 and 80/32 read as \textit{I}-width or \textit{T}-width/ratio by a fixed rule & 1$\ddagger$ & 4/6 \textit{T}; 7/10 \textit{I} & ``control width or ratio''\\
B R1 & Frame-8 type robust to \textit{I}$\to$\textit{T} feedback & 1$\ddagger$ & full-width LSTM 80/80: 0/12 preserved & fails\\
B R2 & nine pre-query thresholds with feedback & 1$\ddagger$ & 5 within, 4 not & 5 hold, 4 fail\\
B path & an intervention on the feedback path separates the two routes & 1$\ddagger$ & -- & not run\\
RR3 A & LSTM type follows \textit{T} width (low-confidence guess) & 1$\ddagger$ & 128/53, 64/32, 200/80 all mixed & unresolved\\
RR3 repeats & 128/32 rescaled L2; 128/80, 80/32 by the RR2 rule & 1$\ddagger$ & 22/30 \textit{I}, 6/30 \textit{T}; 17/20 \textit{T}; 15/30 \textit{I} & L2 fails; \textit{T}-width; mixed\\
RR3 GRU & $\Delta=p_I(40/80)-p_I(107/107)>0$ & 1$\ddagger$ & $\Delta=-0.400$, $p=0.00072$ & fails\\
RR3 bank & LSTMs sharing a training bank agree in type & 1$\ddagger$ & $p=0.446$ & fails\\
Q6 M1, M2 & X1 and X2 larger in \textit{T}-type LSTMs (two sets) & 1$\ddagger$ & $p=1.0\times10^{-5}$ $\times4$ & holds\\
Q6 M3 & X1 $\ge$ 0.3 reproduces the swap type in $\ge$ 85\% & 1$\ddagger$ & 36/36; 32/32 & holds\\
EXP1 P-F1 & share of \textit{I}-type LSTMs rises with feedback dimension & 1$\ddagger$ & $T=119$ (null 88.5), $p=1.0\times10^{-5}$ & holds (weak test)\\
EXP2 P-O1 & type agreement: unrelated $<$ same initial weights $<$ same training data & 1 & 0.533, 0.531, 0.552; only part 2 holds & unresolved\\
EXP2 P-Q1 & training success depends mainly on initial weights & 1$\ddagger$ & part 1 holds in GRU 40/80 only & unresolved\\
EXP2 P-U1--U3 & failed runs: far misses not \textit{I}-dependent; near misses partly in both modules; near vs far by architecture & 1$\ddagger$ & see v3 & U1 split; U2 fails; U3 holds\\
EXP2 P-G1 & failed GRU 40/80 runs qualify when training continues, near misses more often & 1$\ddagger$ & 129/144; 102/104 vs 27/40 & holds\\
Ring task & validation networks of each type: $s>0.5$ & 1$\ddagger$ & \textit{I} 71/71; \textit{T} 35/36 & holds\\
Monkeys & each animal: $s>0.5$ & 1$\ddagger$ & E 0.945; P 0.968 & supported (consistency test)\\
\bottomrule
\end{longtable}
}

\clearpage
\subsection*{D. Supplementary figures}

\begin{figure}[!htbp]
\centering
\includegraphics[width=\linewidth]{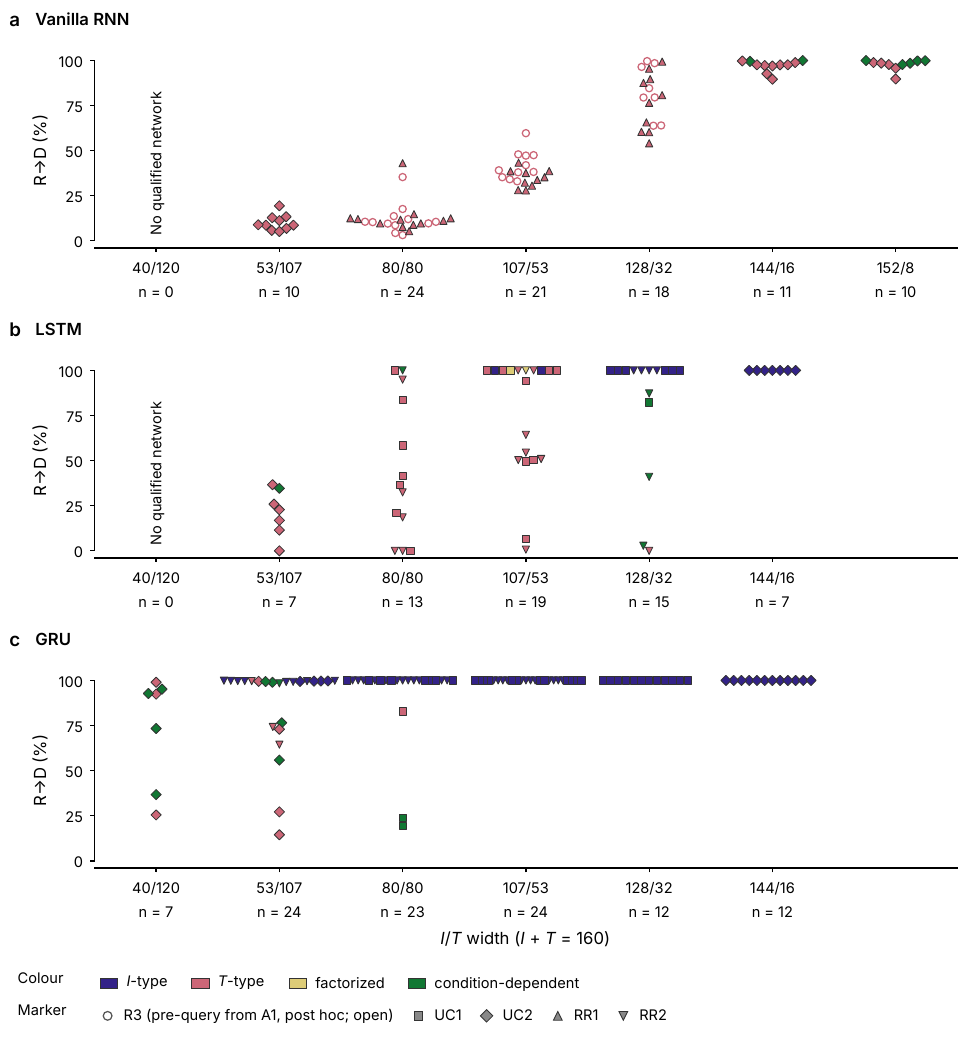}
\caption{\textbf{Every network on the main line.} Pre-query \textit{I}-swap R$\to$D (B pool) of each qualified network, by \textit{I}/\textit{T} split ($\textit{I}+\textit{T}=160$); colour, Frame-8 type; marker, cohort. Open circles: R3, whose pre-query values come from a post hoc analysis. (A) Vanilla RNNs. (B) LSTMs. (C) GRUs.}
\end{figure}

\begin{figure}[!htbp]
\centering
\includegraphics[width=\linewidth]{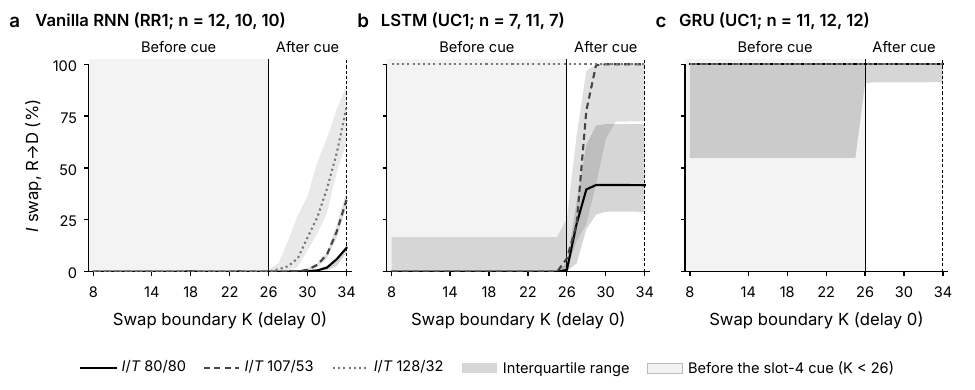}
\caption{\textbf{When the dependence on \textit{I} changes.} \textit{I}-swap R$\to$D at every boundary from 8 to the last boundary before the query (delay 0; median and interquartile range per split). (A) RR1 vanilla RNNs. (B) UC1 LSTMs. (C) UC1 GRUs. Shaded, boundaries before the slot-4 cue; solid line, the cue; dashed line, the last boundary before the query. The curves show when the dependence shifts, not when a rule is written. In the gated networks the curves are flat before the cue: networks that depended on \textit{I} at boundary 8 stayed there, and the others stayed near zero. None of the 94 qualified vanilla RNNs of R3, RR1 and UC2 reached 50\% at boundary 8 in both delays.}
\end{figure}

\begin{figure}[!htbp]
\centering
\includegraphics[width=0.6\linewidth]{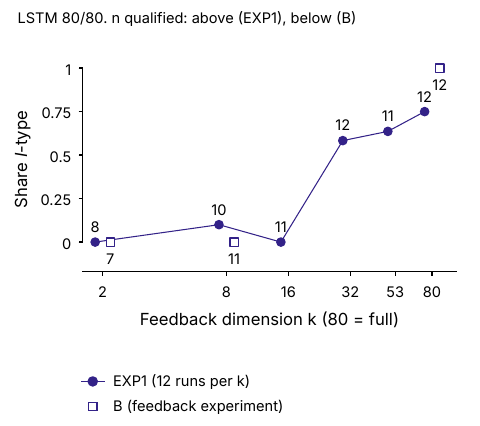}
\caption{\textbf{Feedback from \textit{I} to \textit{T}.} Share of \textit{I}-type LSTMs at 80/80 against the dimension $k$ of a low-rank feedback from \textit{I} to \textit{T} ($k=80$ is full rank). Filled, EXP1 (12 runs per level); open, B. Numbers, qualified networks. The prediction that the share rises with $k$ (P-F1) held, but it was a weak test, since B had already shown both ends. With feedback, a swap of \textit{I} at boundary 8 also changes \textit{T} on later frames, so the Frame-8 type no longer shows where the context is held: in the full-width B cell every network was \textit{I}-type at boundary 8, yet the pre-query mean was 29.3\%.}
\end{figure}

\begin{figure}[!htbp]
\centering
\includegraphics[width=\linewidth]{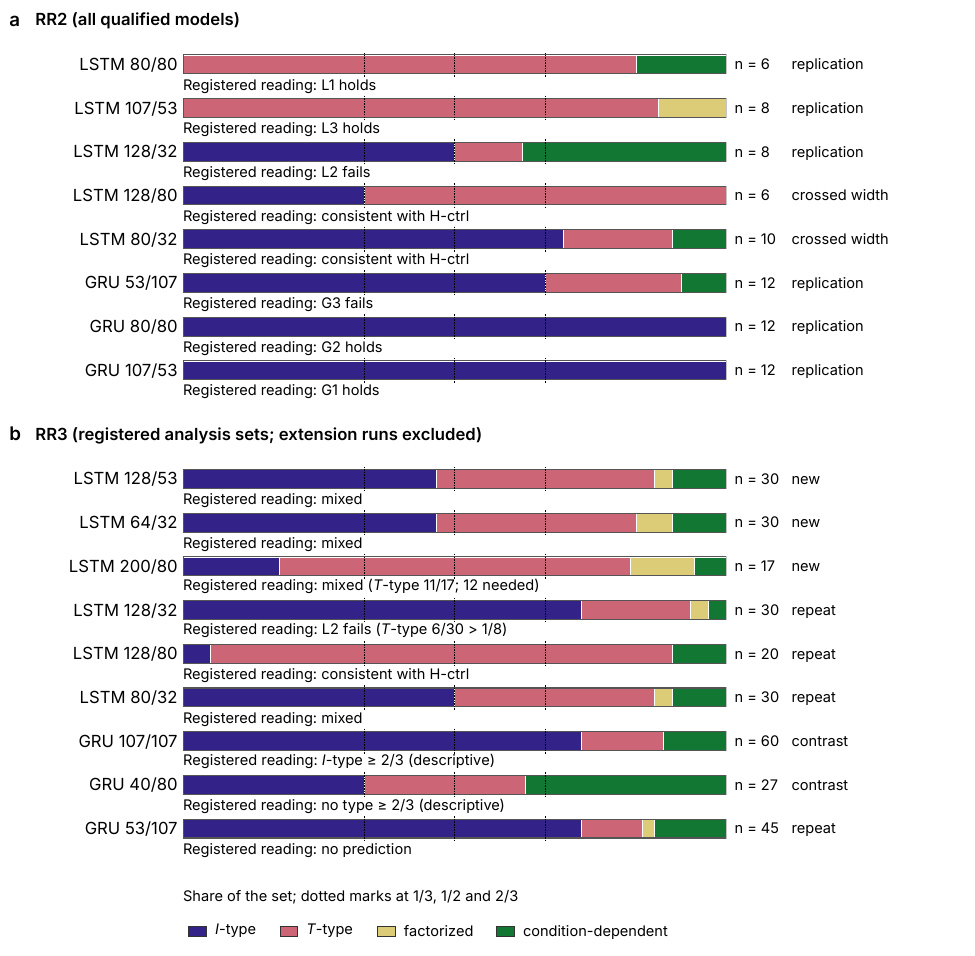}
\caption{\textbf{Replications and crossed widths.} Type composition of every RR2 cell (A) and of the registered analysis sets of RR3 (B; extension runs excluded), with the registered reading of each cell. Dotted marks at 1/3, 1/2 and 2/3. In RR2 the GRU replication met its joint criterion and the LSTM replication did not (L2). In RR3 the three new LSTM cells were all mixed, so whether the width of \textit{T} or the ratio of the widths sets the LSTM type was unresolved; the GRU contrast went against the \textit{T}-width account. Post hoc, the widths of both modules seem to matter. Qualification rates differed widely between RR3 cells (0.28--1.00).}
\end{figure}

\begin{figure}[!htbp]
\centering
\includegraphics[width=\linewidth]{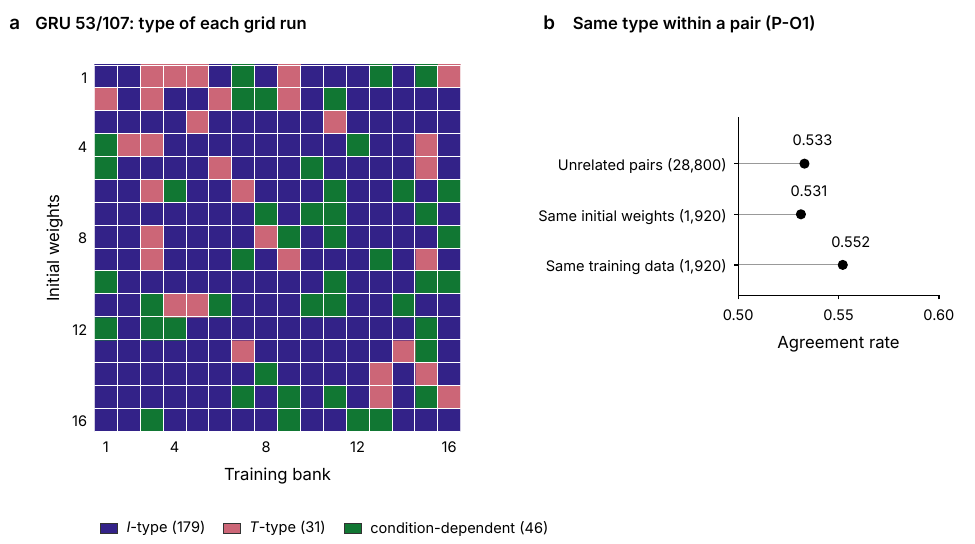}
\caption{\textbf{Initial weights $\times$ training data (EXP2).} (A) Type of each of the 256 runs of GRU 53/107 in a $16\times16$ grid of initial weights (rows) and training banks (columns); all 256 qualified. (B) Share of pairs with the same type: unrelated pairs, pairs with the same initial weights and pairs with the same training data. Only the comparison of same training data with unrelated pairs was significant ($+0.019$, $p=0.023$); the registered order as a whole was unresolved.}
\end{figure}

\begin{figure}[!htbp]
\centering
\includegraphics[width=\linewidth]{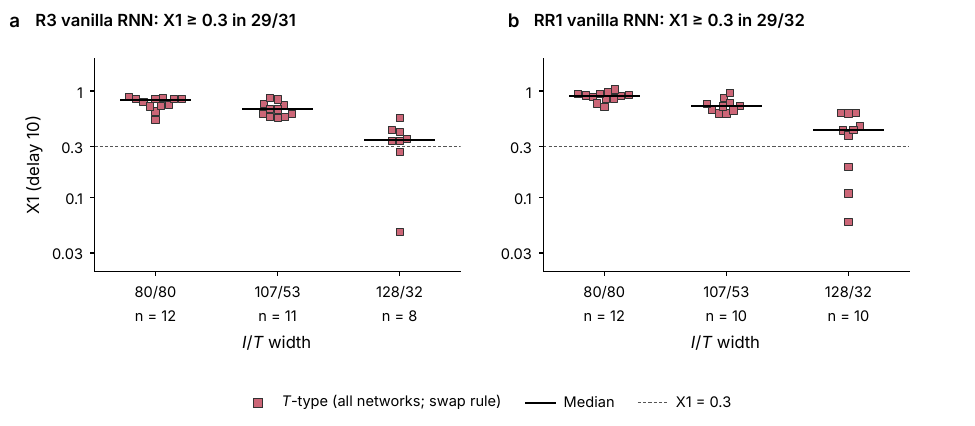}
\caption{\textbf{X1 in vanilla RNNs (descriptive).} X1 at delay 10 for the vanilla RNNs of R3 (A) and RR1 (B), all \textit{T}-type by the swaps. With the threshold of 0.3, two of 31 and three of 32 networks, all at 128/32, would be read as \textit{I}-type. The swap-free criterion reproduced every pure \textit{I}/\textit{T} label in the two LSTM sets (Fig~5) but not in vanilla RNNs.}
\end{figure}

\clearpage
\subsection*{E. Side lines}

The experiments below do not use the Latin square of the main task; in most of them the cue names its target directly. They are reported as side lines. Latin-square versions of selection and insertion, and a direct version of reordering, are being prepared.

\paragraph{S1: sequence working memory.} Six settings (forward or reverse report of a short sequence with the rule set by a block symbol, a cue, or a context together with a cue, a mixed setting, and two selection settings) $\times$ three architectures $\times$ three widths $\times$ 12 initializations gave 648 runs, of which 618 qualified. Of the primary family of six predictions, P5$'$ held: in the context setting, dependence on \textit{I} before the cue correlated with the effect of replacing the \textit{T}$\to$\textit{I} signal ($\rho_w=0.641$, the mean of the Spearman correlations within GRUs, LSTMs and vanilla RNNs weighted by $n-1$, with $p$ from permuting networks within each architecture; $p\times6=6.0\times10^{-5}$, a Bonferroni bound over the six primary predictions), mostly through the separation between types. P1, P7 and P10 cannot pass Holm's correction under the recorded analysis, and P2 and P3 belong to a part that has not been frozen. Of the secondary predictions, four held and one failed; of 45 exploratory trend tests, 20 had $p<0.05$ uncorrected and 8 survive Holm's correction over all 45 (post hoc), all in the vanilla RNN.

\paragraph{S2: selection and retro-cue.} Of 1,044 networks trained on selection, retro-cue, label, swap and rank tasks, 1,024 qualified. Here and below, $m$ is the share of queries whose answer follows the donor when the state of \textit{I} is swapped after the cue. All three primary predictions held: dependence on \textit{I} ($m$) \emph{decreased} with \textit{I} width in both selection arms and in the retro-cue task (Holm $p=3.0\times10^{-5}$, $3.0\times10^{-5}$ and $0.00061$), the opposite of the main task's pre-query trend; widening \textit{I} also narrowed \textit{T}. The retro-cue result lies near the floor (every cell median at most 0.040), and in the 75\% cue-validity condition every network had $m=0$, so the predictions G1--G3 hold or cannot be tested only at the floor.

\paragraph{Insertion and replacement.} Networks stored a sequence and inserted an item at the end, at the front or at a cued position, or replaced the item at a cued position (1,008 runs; 1,002 qualified). The registered hypothesis was mixed: of eight primary trend tests, only one held (LSTM insertion at a cued position, dependence on \textit{I} rising with \textit{I} width; Holm $p=0.020$). The author's predictions that insertion at the end or front behaves like selection were not supported, and the prediction that the vanilla RNN is weakly affected held. In insertion at the end or front the medians of $m$ were at or near zero at every width, so tests predicting a fall had little room to show one. Post hoc analyses of which queries move with \textit{I}, run after this record, are descriptive and enter no verdict.

\paragraph{Training order.} In early LSTM experiments at 128/32 with a fixed number of updates (not the curriculum above), reordering the training batches, with seeds listed in advance, changed the type between \textit{I}-type and \textit{T}-type in 3 of 20 pairs in which both branches qualified, and changed it otherwise in 2 more. These runs carry no external time stamp and are exploratory.

\end{document}